# Multicomponent detection of the 7 September Forbush decrease and its contrast with the preceding geomagnetic disturbance

***T.Karapetyan, A.Chilingarian, B.Sargsyan***

## Abstract

We investigate why the geomagnetic disturbance on 6 September 2025 produced only weak or ambiguous cosmic- ray modulation, whereas a substantially stronger multicomponent particle depression developed on 7 September. One- minute measurements from the Aragats and Nor Amberd neutron monitors, simultaneous neutron- and penetrating- muon- sensitive selections from the Aragats SEVAN detector system, additional ASNT particle channels, the East- European SEVAN network, and the Aragats magnetometer were compared with NASA OMNI solar- wind data and CME information. On 6 September, the local geomagnetic field underwent large changes, but the particle records did not show a comparably clear, network- wide decrease. On 7 September, a coherent depression was observed across neutron-, muon-, charged-, neutral particle channels. Nor Amberd and Aragats neutron monitors reached broad minima at 06:13 and 06:23 UT, respectively; the SEVAN Aragats 100 channel and the penetrating-muon detector reached minima near 06:24 UT. Moussala reached its minimum near 07: 06 UT in the 010 channel, while other European stations showed different minimum times. The particle minimum preceded the local geomagnetic $B_X$ minimum near 08:16 UT by approximately two hours. Solar- wind data indicate that the 6 September disturbance developed during the interaction of a coronal- hole high-speed stream with a CME shock/sheath, whereas the stronger 7 September depression occurred after entry into a low- density, enhanced, smoothly rotating magnetic- field interval consistent with a magnetic cloud. These observations demonstrate that the intensity and timing of ground-level cosmic-ray modulation cannot be inferred from the magnitude of the preceding local geomagnetic disturbance alone.

## 1. Introduction

Forbush decreases (FDs) are transient depressions of galactic cosmic-ray (GCR) intensity associated with interplanetary magnetic disturbances, including coronal mass ejections (CMEs), their shocks and sheaths, magnetic clouds, and corotating interaction regions. Their temporal profiles and amplitudes depend on the evolving interplanetary magnetic structure, particle rigidity, and the directional response of ground-based detectors. Neutron-monitor and muon observations provide complementary information on cosmic-ray modulation, while geographically distributed measurements can reveal pronounced anisotropy and differences in the timing of particle-flux minima (Munakata et al., 2005; Blanco et al., 2024; Mishev et al., 2024).

Recent investigations have shown that unusually rapid and anisotropic FDs cannot always be adequately characterized by a single global intensity curve. Mishev et al. (2024), analyzing the 24 March 2024 event, reported substantial differences in the timing of the deepest decrease among neutron monitors and a strongly directional particle distribution. Blanco et al. (2024) used simultaneous neutron and muon measurements to investigate changes in the cosmic-ray spectrum and directional response during the passage of an interplanetary disturbance, demonstrating the importance of measurements sensitive to different primary-particle rigidities.

The 6–7 September 2025 event is of particular interest because its unusual properties have already been established independently. Balabin, Germanenko, and Gvozdevsky (2026) analyzed the worldwide neutron-monitor observations and reported an exceptionally strong, short-lived, and anisotropic FD. The decrease exceeded 20% at some stations, while many others registered decreases of approximately 10%. Recovery occurred within several hours, unusually rapidly for a strong FD. Significant differences between neighboring polar neutron monitors demonstrated the importance of the directional particle distribution. These observations provide the global context for the present investigation and show that the September event cannot be interpreted simply as a conventional, spatially uniform decrease of GCR intensity.

The present study complements that analysis using the multicomponent measurements of the Aragats Space-Environmental Center and the international Space Environment Viewing and Analysis Network (SEVAN). The Aragats installations combine neutron monitors, the Aragats Solar Neutron Telescope, SEVAN and SEVAN Light detectors, and an independent penetrating-muon detector. SEVAN stations at different geographical locations and altitudes register several secondary-particle populations with related detector configurations, allowing the temporal development of the disturbance to be compared across different particle selections (Chilingarian et al., 2003, 2005, 2018; Aznauryan and Chilingarian, 2025).

An important feature of the September event is the contrast between the two consecutive days. On 6 September, a pronounced local geomagnetic disturbance occurred without an equally clear multicomponent cosmic-ray depression. On 7 September, a coherent decrease appeared in neutron-sensitive, muon-sensitive, charged, and neutral secondary-particle channels, with the principal Aragats particle minima preceding the subsequent local geomagnetic-field minimum. The simultaneous particle measurements and their comparison with European SEVAN stations make it possible to examine this contrast without relying exclusively on the worldwide neutron-monitor response.

The atmospheric-electric observations provide an additional, but less certain, aspect of the event. Earlier measurements at Aragats demonstrated the importance of separating geomagnetic-storm-associated near-surface electric-field variations from meteorological disturbances (Chilingarian, 2025). Investigations at Lomnický Štít also illustrate the sensitivity of secondary-particle and atmospheric-electric measurements to local electrical conditions (Kudela et al., 2017). More recently, Sun et al. (2026) reported atmospheric-electric disturbances during the May 2024 geomagnetic storm but emphasized the difficulty of uniquely identifying their physical origin. Because persistent cloud cover accompanied the September event at Aragats, its near-surface electric-field response must be interpreted cautiously.

Here we concentrate on the additional observational information provided by the Aragats detectors and the European SEVAN network. Our principal objective is to characterize the contrast between the 6 and 7 September disturbances, establish the timing and amplitudes of the multicomponent particle response, and compare these measurements with the evolving interplanetary and local geomagnetic conditions. The near-surface electric-field observations are retained as a secondary result, without assuming that their temporal association establishes a direct causal connection.

## 2. Instruments, data, and analysis

At Aragats (3200 m a.s.l.) we use the Aragats neutron monitor (ArNM), the SEVAN/SEVAN Light detector system, ASNT particle channels, the separate 3-cm penetrating-muon detector beneath 7.5 cm of lead, the three-component magnetometer, the MAKET EFM-100 near-surface electric-field record, the all-sky cloud camera, and the automatic meteorological station. A central advantage of SEVAN is that neutron-sensitive neutral selections and penetrating-muon-sensitive selections are recorded simultaneously within one detector system; their relative timing is therefore not affected by clocks, site separation, or different local atmospheric histories. Two additional EFM-100 instruments at GAMMA and SKL provide independent tests of the spatial coherence of the electric-field response. The Nor Amberd neutron monitor (NANM; 2000 m a.s.l.) provides an independent neutron measurement at the same effective vertical cutoff rigidity of approximately 7.1 GV. One-minute particle, geomagnetic, NSEF, and meteorological data are used throughout the event analysis. Broad event times are determined from centered 60-min running means; isolated acquisition artifacts are excluded from physical interpretation.

The network dataset analyzed here contains the SEVAN coincidence 010 channel from Hamburg, Prague, Lomnický Štít, and Moussala for 6–7 September. The Zagreb file contains no usable time series. For direct comparison, each station is smoothed with a centered 60-min running mean and expressed relative to its own 6 September 00:00–02:00 UT reference. The 010 channel is treated here as the same network selection at each station; differences in altitude, geomagnetic cutoff, overburden, and local response must be considered when comparing amplitudes.

EXPACS/PARMA calculations for Aragats were performed for 4–9 September 2025 for secondary gamma rays, electrons/positrons, muons, neutrons, and protons above 5 MeV. EXPACS does not ingest the measured hourly Aragats temperature profile or solar-wind parameters directly. Its date-dependent primary cosmic-ray input carries solar modulation into the calculated atmospheric secondary flux. NASA OMNI one-minute data provide the interplanetary magnetic field, solar-wind velocity, proton density, and proton temperature. NASA CCMC/DONKI information is used to identify the HSS/CME context.

## 3. Observational results

The daily comparison first establishes that 7 September, rather than 6 September, contains the strongest neutron depletion. The Aragats neutron monitor and the EXPACS neutron flux above 5 MeV both reach their six-day minimum on 7 September; across 4–9 September the six daily values correlate at approximately $r = 0.76$. This agreement does not imply that EXPACS reads the solar wind directly. It shows that the date-dependent primary modulation used by EXPACS produces a neutron variation coherent with the independent ground measurement. The absence of a comparable daily minimum on 6 September motivates the one-minute comparison of the two successive geomagnetic stages.

The six-day comparison of measured neutron-monitor intensity with the EXPACS calculation is presented in Fig. 1.

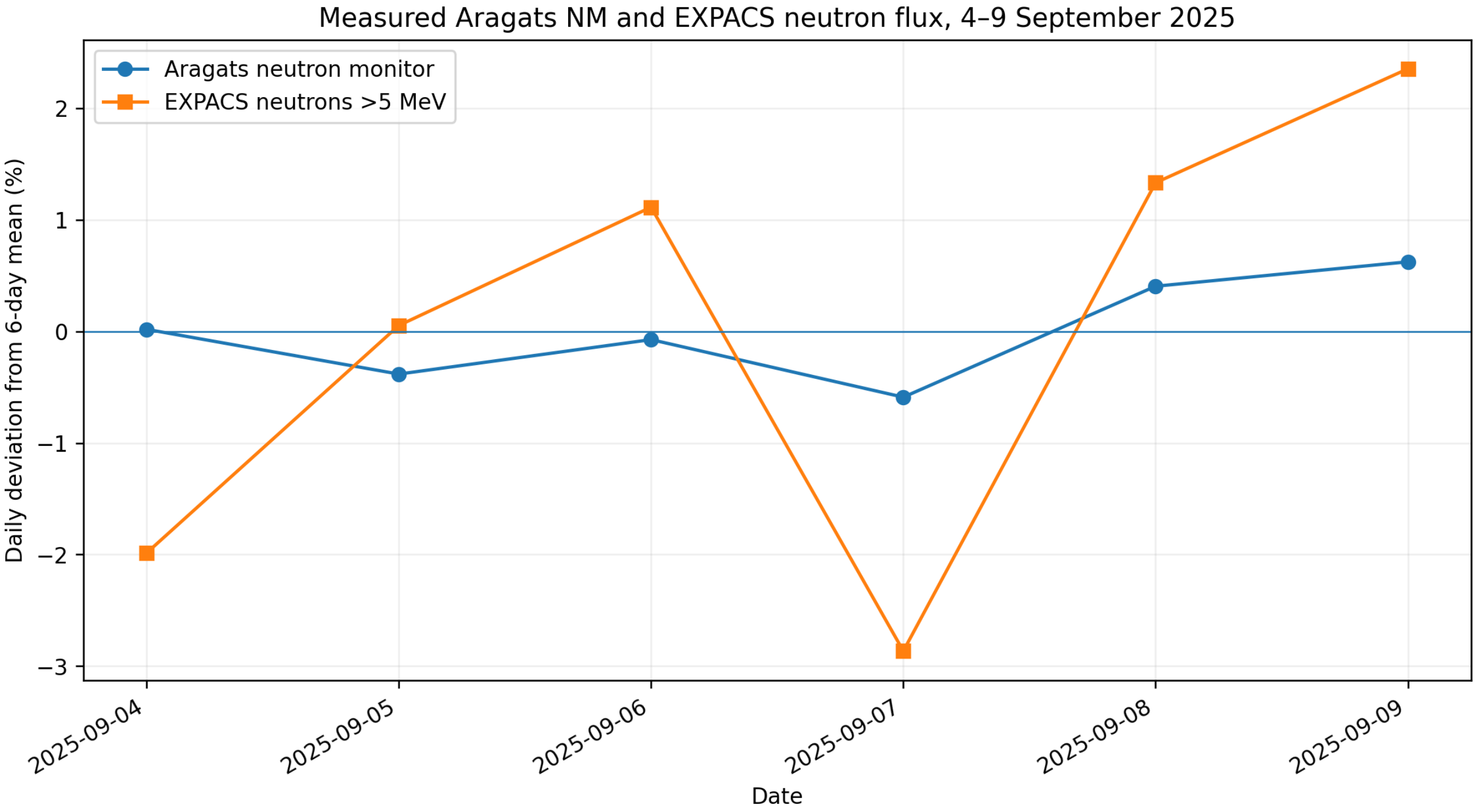

Figure 1. Daily Aragats neutron-monitor intensity and EXPACS neutron flux above 5 MeV, normalized to their six-day means. Both identify 7 September as the minimum; the six daily points have Pearson $r \approx 0.76$.

The one-minute records distinguish two different responses. On 6 September, $B_X$ underwent a large depression and strong fluctuations, but neither the neutron nor the penetrating-muon records show an equally clear and coherent broad decrease; this stage is therefore treated as a geomagnetic disturbance with weak or developing cosmic-ray modulation, not as an established Forbush decrease. On 7 September, the particle response becomes unambiguous. Nor Amberd and Aragats neutron monitors reach broad minima near 06:13 and 06:23 UT, while the independent SEVAN Aragats 100 channel and penetrating-muon detector reach minima near 06:24 UT. The local geomagnetic $B_X$ component reaches its broad minimum later, near 08:16 UT, and the positive NSEF response reaches its morning maximum near 09:00 UT. Thus the data define an ordered sequence: multicomponent particle depletion first, the strongest local geomagnetic response approximately two hours later, and the NSEF maximum after a further 40–45 min.

The one-minute particle records used to distinguish the two successive episodes are compared in Fig. 2.

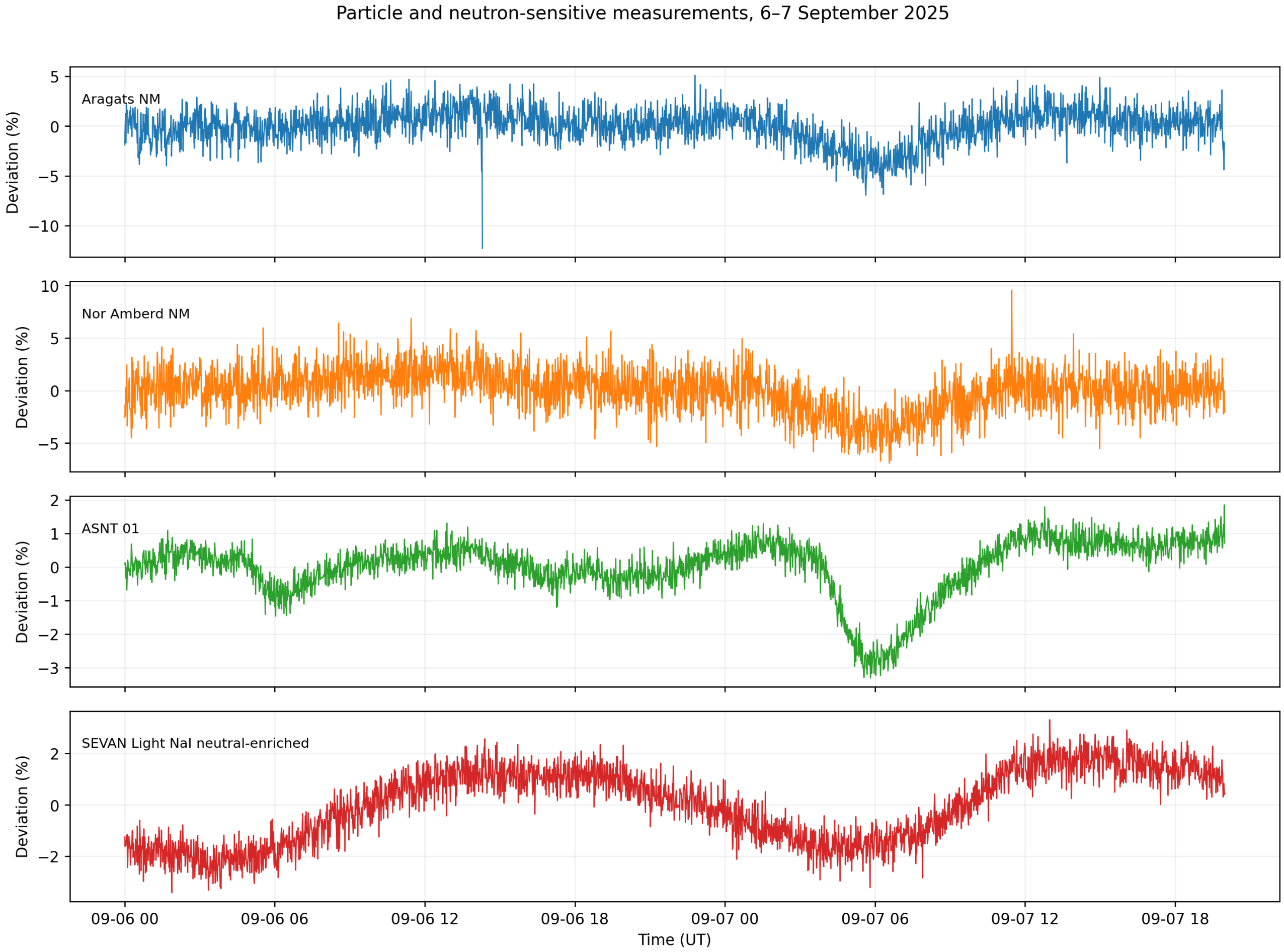

*Figure 2. Particle and neutron-sensitive measurements at Aragats/Nor Amberd during 6–7 September 2025. The second episode on 7 September produces the clearest common particle depression.*

To examine the local geomagnetic and atmospheric-electric evolution independently of the particle records, Fig. 3 displays the three magnetic components together with NSEF.

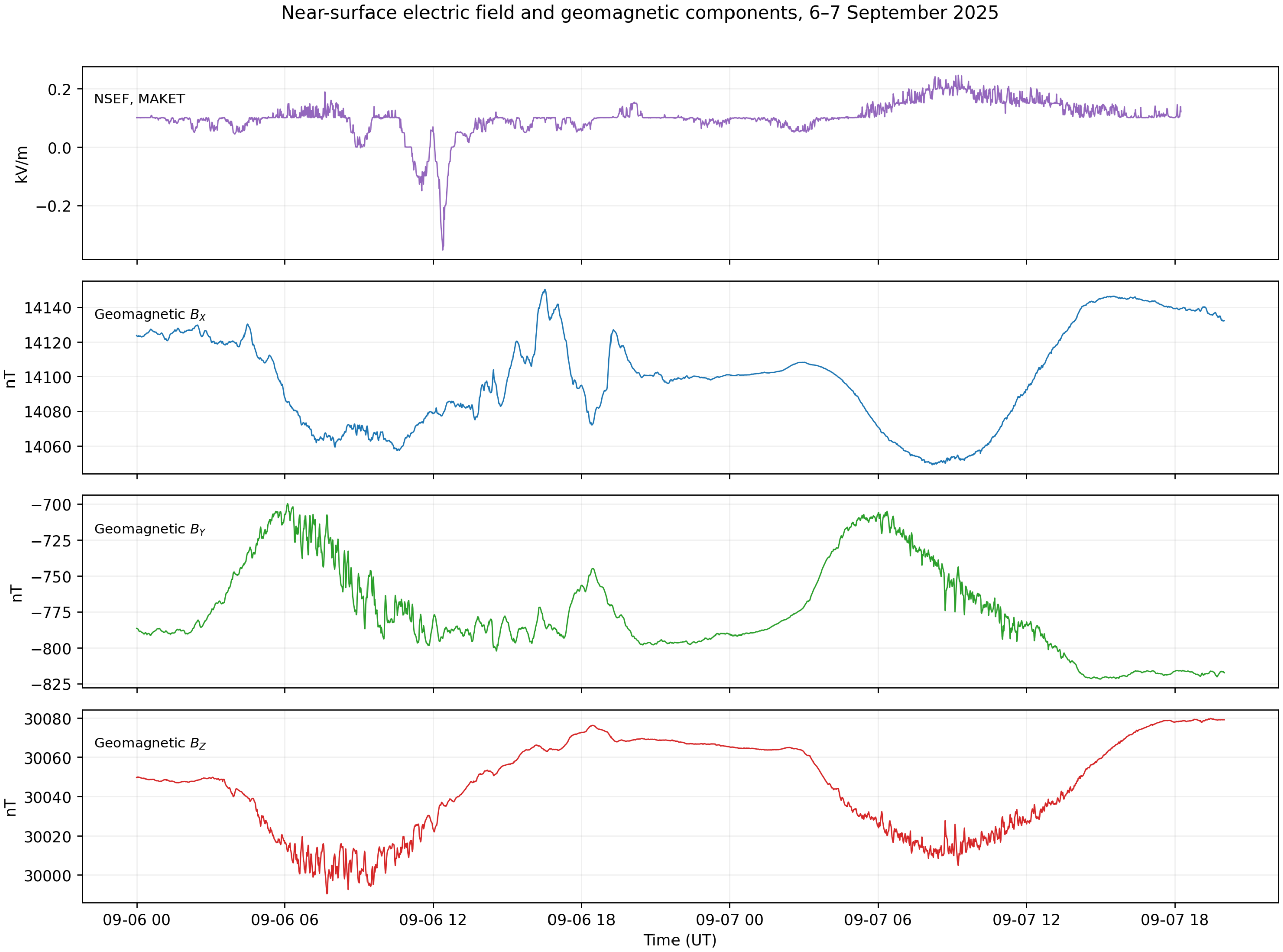

*Figure 3. MAKET NSEF and Aragats geomagnetic BX, BY, and BZ during 6–7 September. The magnetic system is already disturbed on 6 September and undergoes further substantial evolution on 7 September.*

The timing of the neutron-monitor, geomagnetic, and electric-field extrema on 7 September is resolved in Fig. 4.

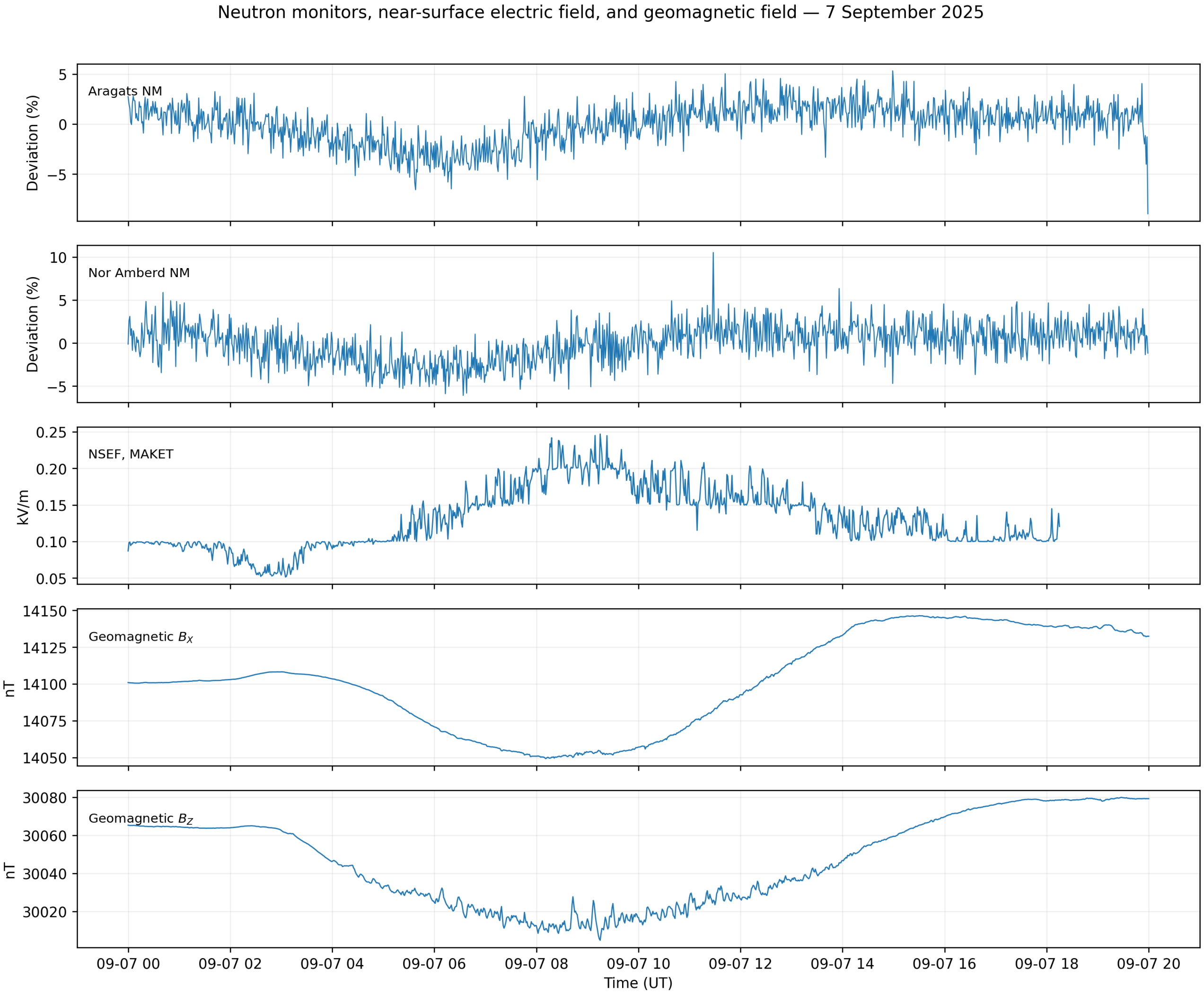

Figure 4. One-minute comparison for 7 September, 00:00–20:00 UT. The neutron-monitor depression occurs first, followed by the B_X minimum and then the positive NSEF maximum; the independently measured muon minimum is listed in Table 4.

A common-axis comparison of the selected SEVAN Light count rate, $B_{X,}$ and NSEF for both days is shown in Fig. 5.

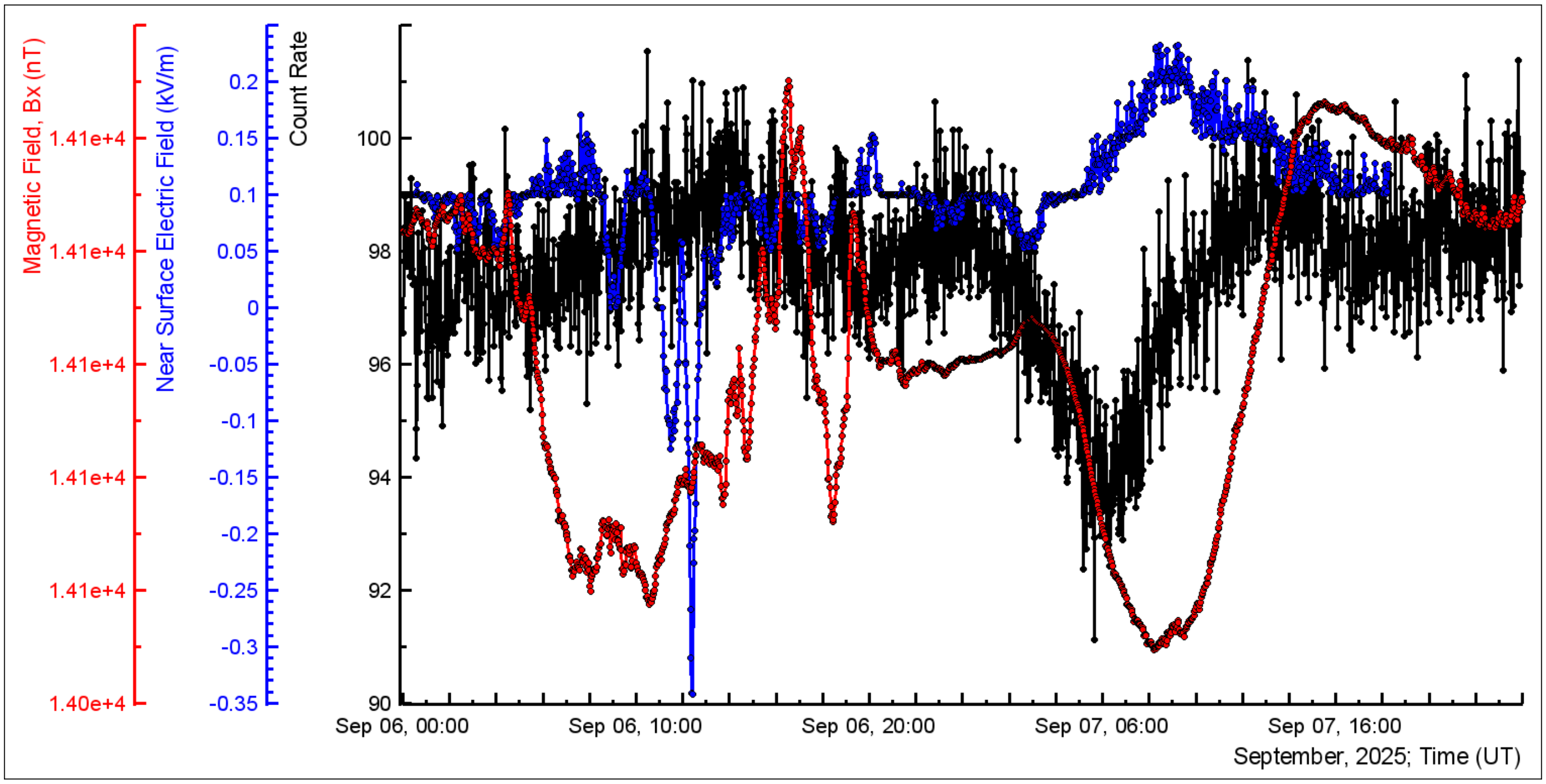

Figure 5. Principal combined time series for 6–7 September 2025: selected SEVAN Light particle count rate (black), local geomagnetic $B_X$ (red), and MAKET near-surface electric field (blue). The common time axis displays the ordered particle–geomagnetic–NSEF response and the different behavior of the two days.

The all-sky images show extensive, persistent cloud cover during the disturbance. The automatic station recorded no precipitation in the supplied 6–8 September series, but meteorological variability was not negligible. During 06:00–10:00 UT on 7 September, relative humidity ranged from 29% to 73%, wind speed from 2.2 to 12.5 m s−1, and pressure from 694.2 to 694.8 hPa. High or layered cloud can remain present when near-surface relative humidity is moderate. These observations rule out calling the NSEF interval fair weather and require the electric-field result to be discussed separately from the much more secure, network-wide particle depression.

The cloud-camera observations and measured meteorological variables used to assess the NSEF interpretation are presented in Fig. 6.

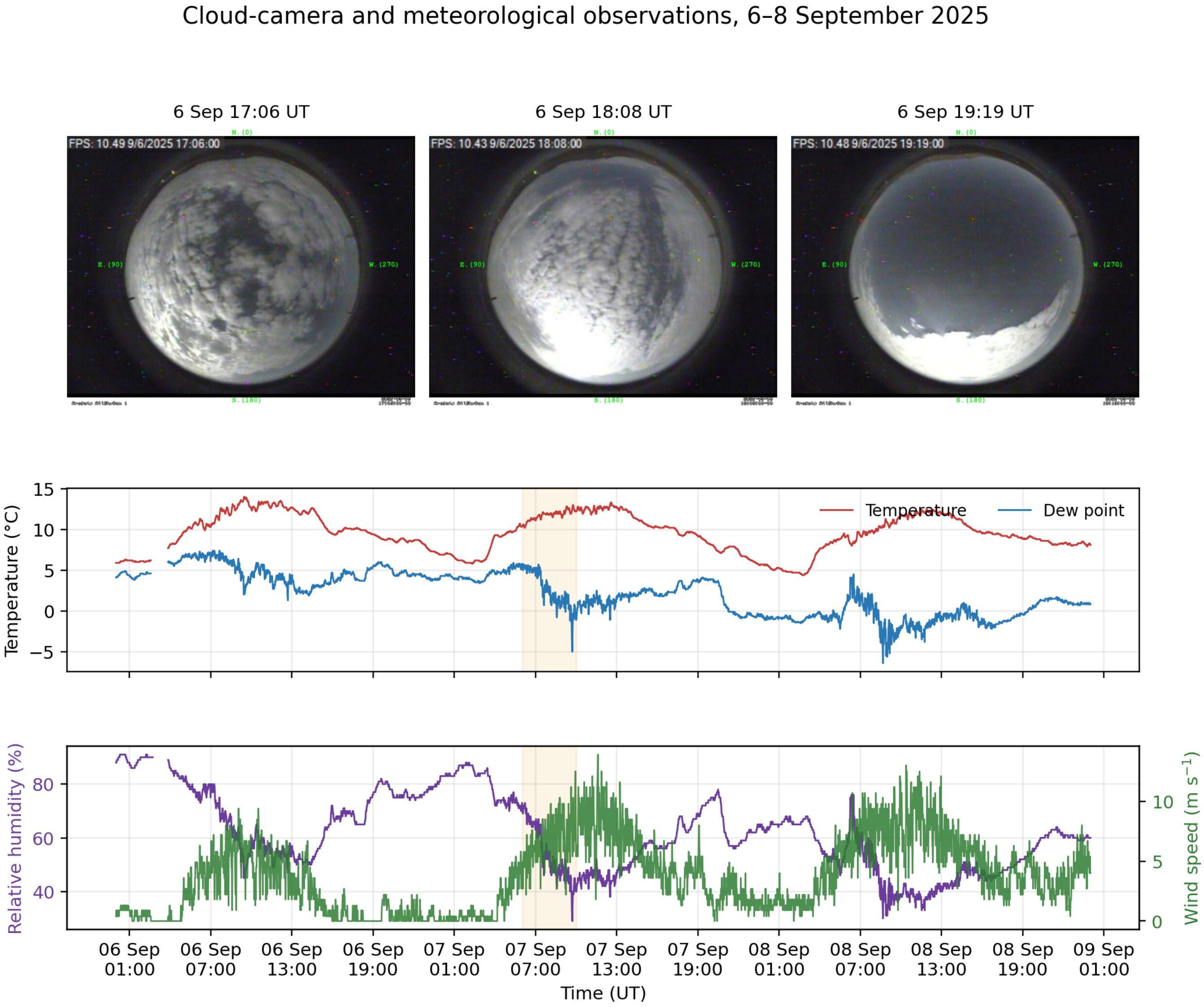

Figure 6. Cloud-camera and meteorological context. Top: genuine Aragats all-sky images at 17:06, 18:08, and 19:19 UT on 6 September showing extensive cloud cover. Bottom: measured temperature, dew point, relative humidity, and wind speed from 6–8 September; shading marks 06:00–10:00 UT on 7 September, containing the particle, $B_X$, and NSEF sequence. No rain was recorded.

## 4. Interplanetary environment and multicomponent response

NASA observations show that the two ground-level episodes occurred during different parts of a compound heliospheric disturbance. A coronal-hole high-speed stream began near 04:20 UT on 6 September as the solar-wind speed increased from approximately 400 to 600 km $s^{-1}$. The CME launched on 4 September subsequently reached Earth on 6 September; CCMC reports an observed shock at 13:51 UT and Kp reaching 5. The morning $B_X$ depression on 6 September therefore began before the reported CME shock and is more naturally associated with the developing high-speed-stream/interaction-region disturbance. The shock and sheath later produced additional geomagnetic activity. After approximately 17 UT, the proton density fell strongly while the magnetic components remained enhanced and rotated smoothly, indicating entry into a magnetic-cloud-like interval.

The coherent 7 September particle/NSEF episode therefore developed after the shock, inside a fast, strongly magnetized, and unusually low-density solar-wind structure. Near the transition to 7 September, the speed remained approximately 500–520 km $s^{-1}$, while the proton density fell below 1 $cm^{-3}$ during parts of the interval. Because dynamic pressure scales approximately as $n_pV^2$, high speed alone cannot explain the intensified response. The stronger cosmic-ray depletion must instead be investigated through the enhanced magnetic field, IMF orientation, turbulence, magnetic-cloud boundaries, and rigidity- and direction-dependent GCR transport.

The network comparison establishes that the 7 September depression is not a local Aragats atmospheric effect. All four usable SEVAN 010 records show a lower daily mean on 7 September than on 6 September. The detailed profiles, however, are not synchronous. Hamburg and Prague reach broad minima near 00–01 UT, Moussala near 07:06 UT, and Lomnický Štít near 09:07 UT. Such timing differences are expected when a disturbed and anisotropic GCR population is sampled through different geomagnetic cutoffs and asymptotic viewing directions.

The station-dependent evolution of the SEVAN 010 count rate across the European network is compared in Fig. 7.

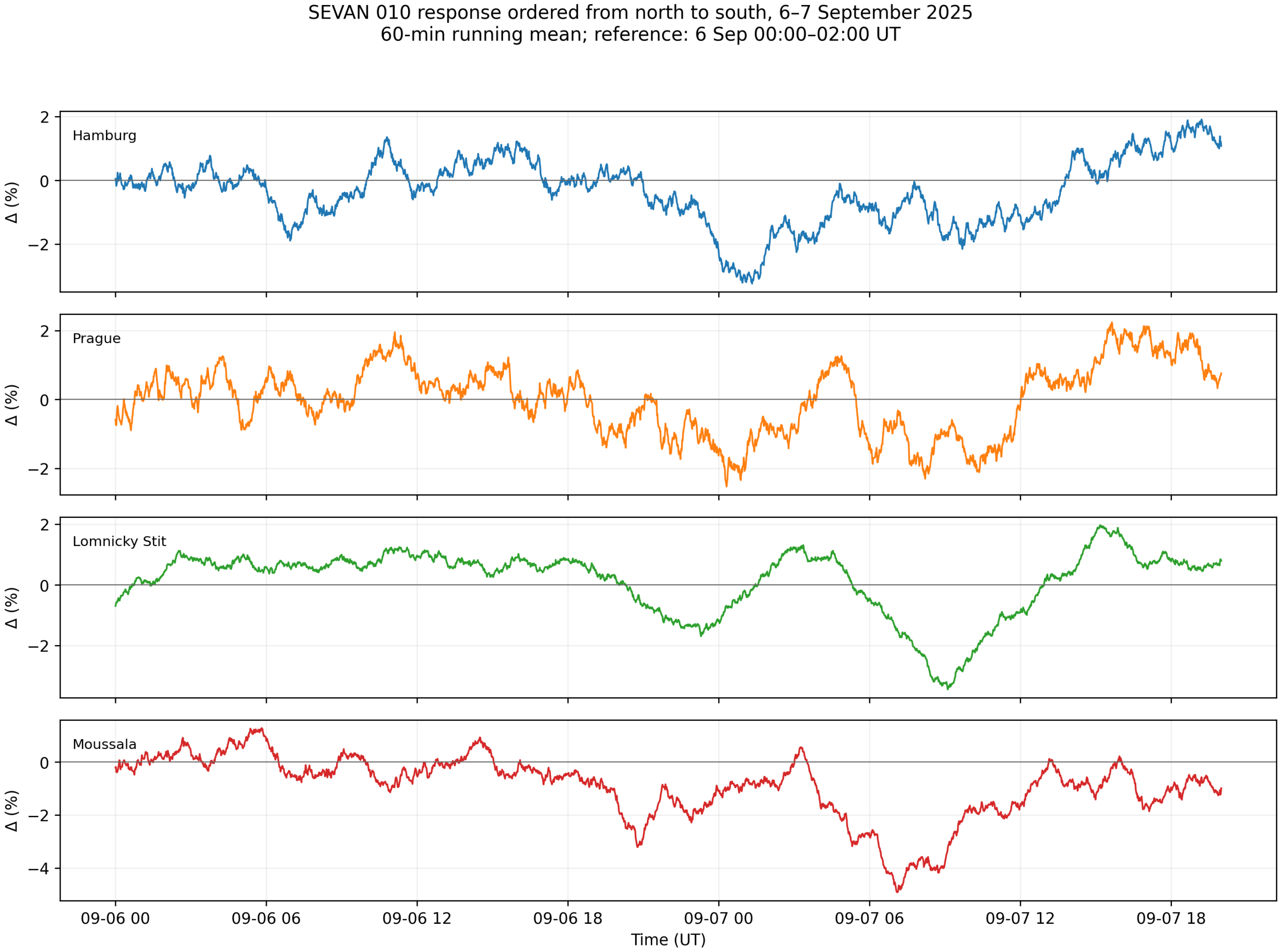

Figure 7. SEVAN 010 response ordered from north to south. Curves are 60-min running means relative to each station's 6 September 00:00–02:00 UT reference.

The station coordinates, elevations, cutoff rigidities, and event characteristics relevant to the network comparison are collected in Table 1.

Table 1. Geographic/event comparison. Moussala is the closest SEVAN-network analogue to Aragats in latitude, mountain altitude, and cutoff rigidity, and it also gives the closest network timing. *The Hamburg cutoff is approximate. †The Prague cutoff is not used in the quantitative comparison because common-model metadata were unavailable.

| Station | Lat. (°N) | Alt. (m) | Rc (GV) | 7 Sep broad min (UT) | Min. Δ (%) | 7 Sep vs 6 Sep daily mean |
| --- | --- | --- | --- | --- | --- | --- |
| Hamburg | 53.57 | 20 | ~2–3* | 01:20 | −3.24 | −0.53% |
| Prague | ~50 | low-altitude† | — | 00:19 | −2.53 | −0.21% |
| Lomnický Štít | 49.2 | 2634 | 3.84 | 09:07 | −3.44 | −0.56% |
| Moussala | 42.1 | 2930 | ~6.2 | 07:06 | −4.91 | −1.17% |
| Aragats | 40.25 | 3200 | ~7.1 | 06:23 (NM) | ~−4 broad event | daily minimum on 7 Sep |
| Nor Amberd | 40.37 | 2000 | ~7.1 | 06:13 (NM) | ~−4 broad event | daily minimum on 7 Sep |

The Moussala–Aragats agreement is especially suggestive. Moussala (42.1°N, 2930 m, Rc ≈ 6.2 GV) is much closer to Aragats (40.25°N, 3200 m, Rc ≈ 7.1 GV) than the northern European stations in both latitude and cutoff rigidity, and it is also a high-altitude mountain detector. Its 07:06 UT minimum follows the Armenian neutron-monitor minima by only ~40–50 min. This correspondence is consistent with a rigidity- and viewing-geometry-dependent disturbance, but a quantitative claim requires asymptotic-cone calculations for the actual 2025 geomagnetic field.

The newly examined SEVAN upper-layer data provide an independent charged-particle test of the 7 September disturbance. The available records contain the 100 coincidence channel at Aragats, Moussala, and Lomnický Štít; the available Prague record is channel 110 and is therefore retained with its correct channel designation rather than treated as identical to 100. All series were analyzed at one-minute resolution and compared after applying a centered 60-minute running mean to identify the broad modulation while suppressing minute-scale counting fluctuations.

The most striking result is obtained at Aragats. The SEVAN Aragats 100 channel reaches its broad minimum at 06:24 UT on 7 September, essentially coincident with the Aragats neutron-monitor minimum at about 06:23 UT and only about 11 min after the Nor Amberd neutron-monitor minimum. Thus, two detector systems with different response functions at Aragats identify the same cosmic-ray modulation time. This coincidence strongly supports a common primary cosmic-ray origin for the morning decrease.

The corresponding upper-layer coincidence-channel measurements, with the Prague 110 channel identified separately, are displayed in Fig. 8.

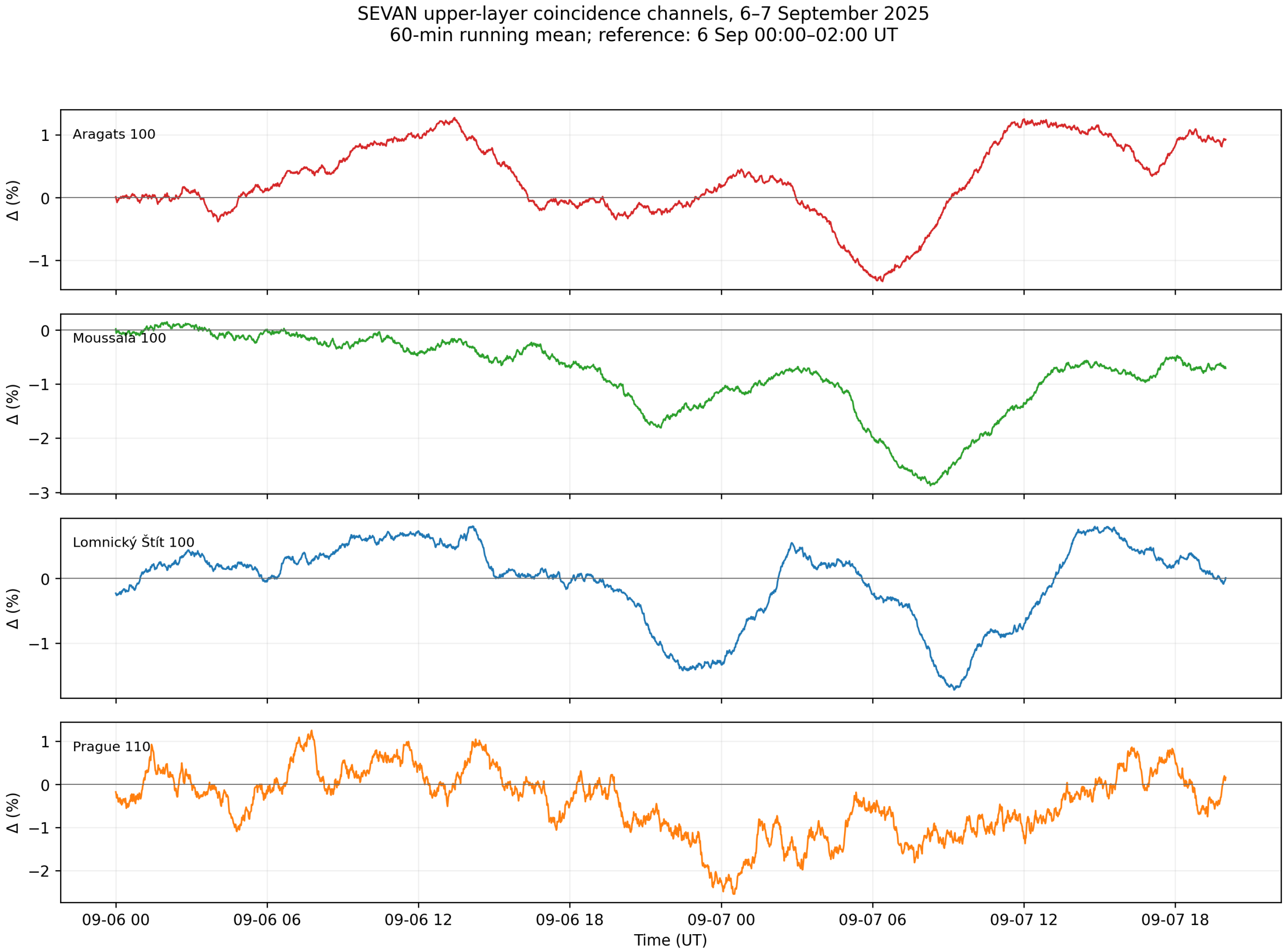

Figure 8. SEVAN upper-layer coincidence channels during 6–7 September 2025. Aragats, Moussala, and Lomnický Štít show channel 100; the available Prague series is channel 110. Curves are 60-min running means normalized to the 6 September 00:00–02:00 UT reference interval.

The network timing is not simultaneous. The 7 September broad minima occur at 06:24 UT at Aragats (−1.34%), 08:18 UT at Moussala (−2.88%), and 09:14 UT at Lomnický Štít (−1.73%). Prague 110 shows an earlier minimum near 00:30 UT (−2.55%). The Aragats–Moussala–Lomnický sequence therefore spans almost three hours. The amplitude does not follow a simple monotonic latitude or altitude dependence, so timing and amplitude must be treated separately.

The minimum times and amplitudes measured in the SEVAN upper-layer coincidence channels are listed in Table 2.

Table 2. Timing of broad minima in the SEVAN upper-layer records. Values are obtained from 60-min running means.

| Station | Channel | 7 Sep minimum (UT) | Depression (%) | Interpretive note |
| --- | --- | --- | --- | --- |
| Aragats | 100 | 06:24 | −1.34 | Coincident with Aragats NM (~06:23 UT) |
| Moussala | 100 | 08:18 | −2.88 | Southern high-altitude station; closest SEVAN analogue to Aragats |
| Lomnický Štít | 100 | 09:14 | −1.73 | Later minimum at northern high-altitude station |
| Prague | 110 | 00:30 | −2.55 | Different coincidence channel; timing not directly equivalent to 100 |

The chronological relationship between the particle minima, magnetic-field minimum, and NSEF maximum is summarized in Table 3.

Table 3. Approximate temporal ordering of the 7 September 2025 particle, geomagnetic, and atmospheric-electric responses.

| Observable | Characteristic time (UT) | Relation to Aragats NM minimum |
| --- | --- | --- |
| Nor Amberd NM minimum | 06:13 | ~10 min earlier |
| Aragats NM minimum | 06:23 | reference |
| SEVAN Aragats 100 minimum | 06:24 | ~1 min later |
| SEVAN Moussala 100 minimum | 08:18 | ~1 h 55 min later |
| Local geomagnetic BX minimum | ~08:16 | ~1 h 53 min later |
| NSEF strongest morning maximum | ~09:00 | ~2.5 h later |
| SEVAN Lomnický Štít 100 minimum | 09:14 | ~2 h 51 min later |

Network observations show that the 7 September particle depression was not generated by local Aragats meteorology. They also reveal station-dependent minimum times, consistent with rigidity- and asymptotic-viewing-direction-dependent sampling of an anisotropic GCR distribution. The network cannot test the atmospheric-electric response because synchronized EFM-100 measurements are unavailable at the European SEVAN stations; that test must instead use the three independent Aragats field mills together with cloud-camera and meteorological controls appropriate to the persistently cloudy interval.

To compare detector selections with different secondary-particle sensitivities at Aragats, Fig. 9 brings the neutron-sensitive, charged, penetrating, and ASNT records onto a common time basis.

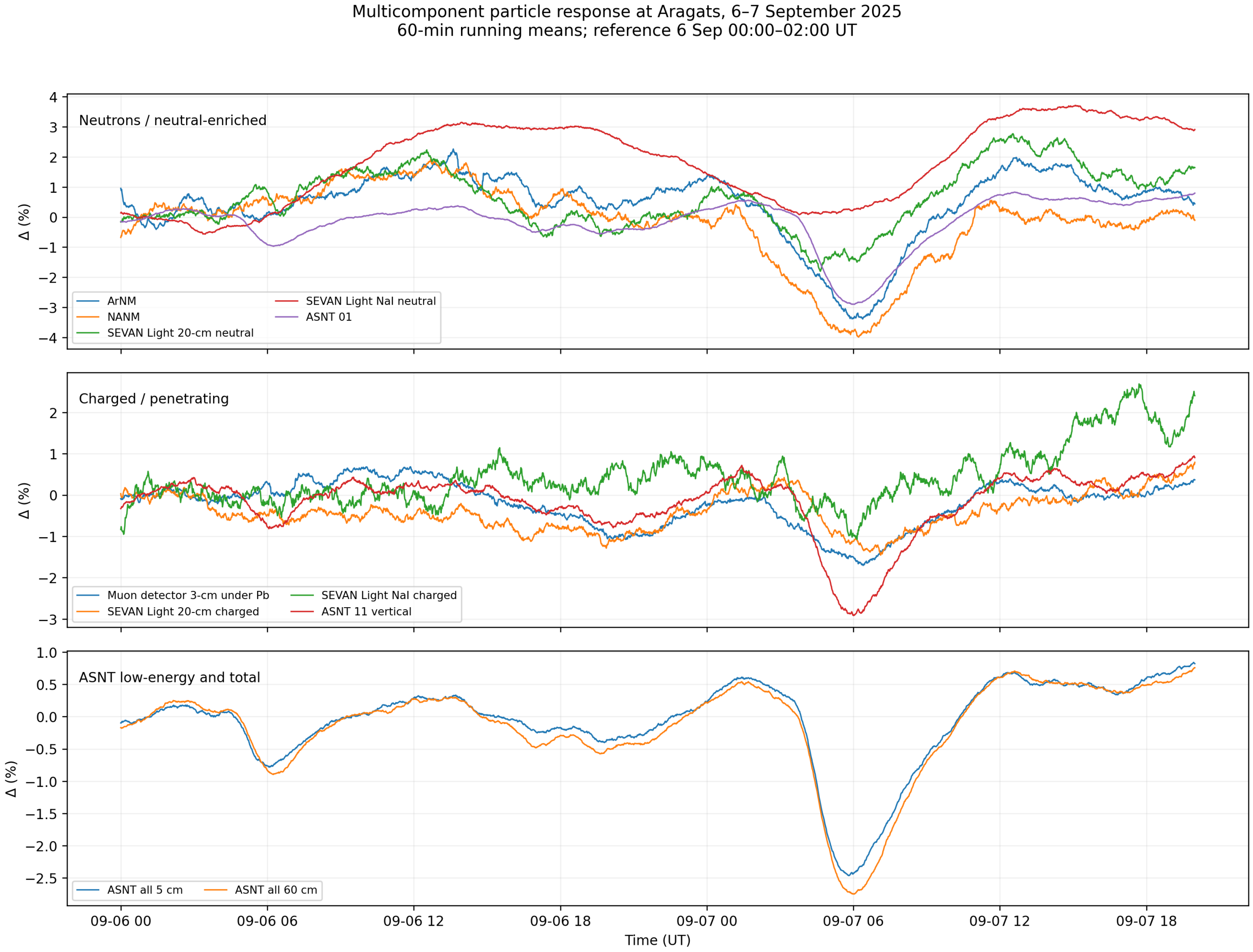

Figure 9. Multicomponent particle response at Aragats during 6–7 September 2025. Top: neutron and neutral-enriched channels. Middle: charged and penetrating populations, including the separate 3-cm muon detector beneath lead. Bottom: ASNT 5-cm and 60-cm integral rates. Curves are 60-min running means relative to 6 September 00:00–02:00 UT.

The distribution of broad-minimum times and amplitudes across these particle channels and stations is summarized graphically in Fig. 10.

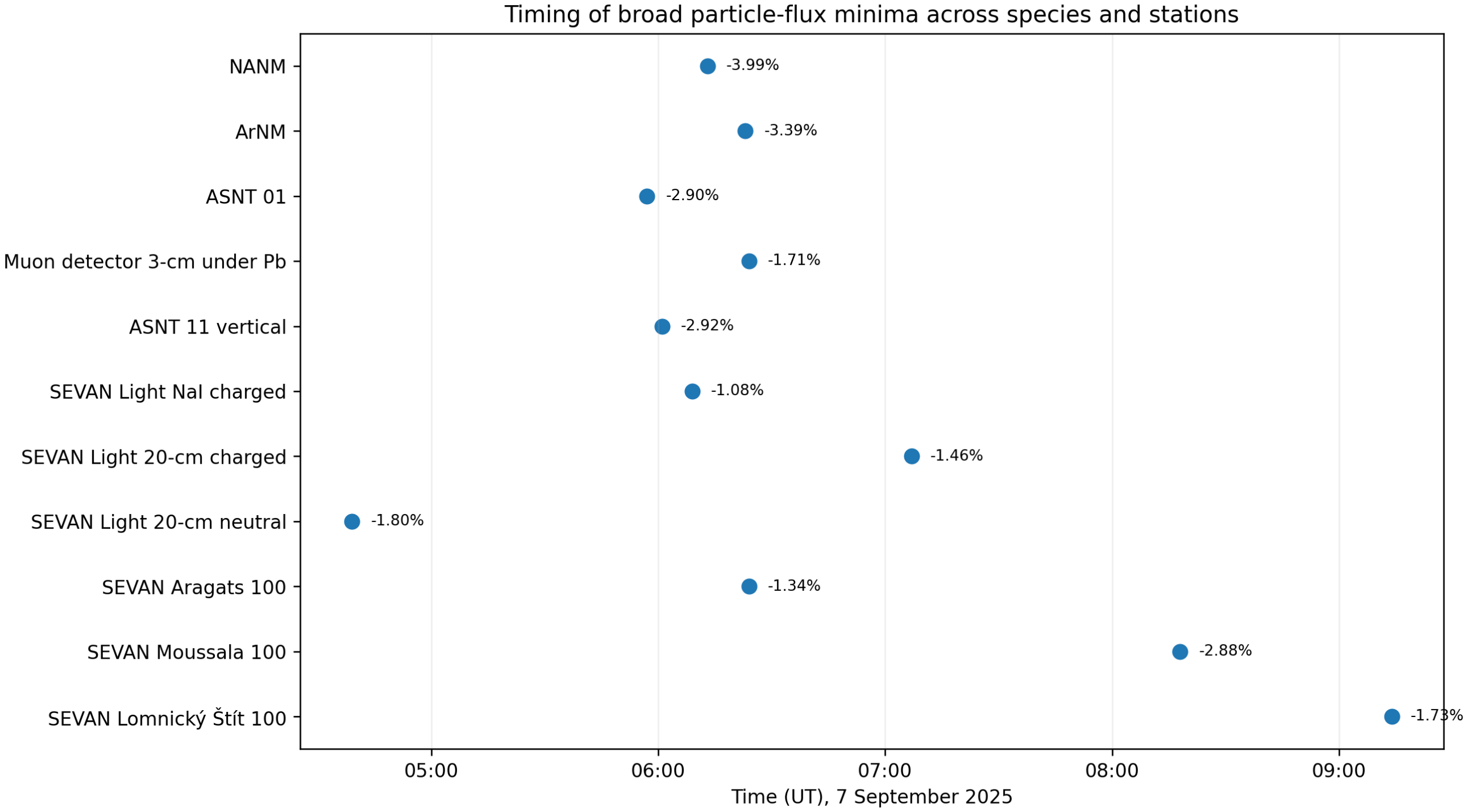

Figure 10. Times and amplitudes of broad particle-flux minima on 7 September. The clustering of several independent Aragats channels near 06 UT contrasts with the later minima at Moussala and Lomnický

The amplitudes are species dependent. With the common 6 September reference, the 60-min minima are about -4.0% at Nor Amberd NM and -3.4% at Aragats NM, about -2.9% in ASNT 01 and ASNT vertical 11, -2.5% in the ASNT 5-cm rate, -2.75% in the ASNT 60-cm rate, -1.71% in the 3-cm penetrating-muon detector, and approximately -1.1 to -1.5% in the SEVAN Light charged-enriched channels. These differences are expected because each channel samples a different mixture of primary rigidities and atmospheric secondaries; the robust quantity for the present event is the common timing and broad morphology.

The broad minima of the Aragats and Nor Amberd neutron monitors, SEVAN Aragats 100, and the independent penetrating-muon detector cluster near 06:13–06:24 UT on 7 September. Other charged and neutral particle channels exhibit minima at somewhat different times, confirming a coherent multicomponent decrease (Fig. 10.. Table 4 compiles the individual detector-channel minima, calculated with the same 60-min smoothing procedure.

Table 4. Broad minima on 7 September obtained from centered 60-min running means. Channel descriptions emphasize detector selection; several channels contain mixed secondary populations.

| Detector/channel | Dominant selection | Minimum UT | Deviation (%) |
| --- | --- | --- | --- |
| Nor Amberd NM | neutrons | 06:13 | -3.99 |
| Aragats NM | neutrons | 06:23 | -3.39 |
| SEVAN Aragats 100 | upper-layer charged / low-energy mixed response | 06:24 | -1.34 |
| Muon detector 3-cm under Pb | penetrating muons | 06:24 | -1.71 |
| ASNT 01 | neutral-enriched, with residual charged contribution | 05:57 | -2.90 |
| ASNT 11 vertical | charged / penetrating | 06:01 | -2.92 |
| ASNT all 5 cm | low-energy charged + gamma/mixed | 05:49 | -2.46 |
| ASNT all 60 cm | integral mixed secondary population | 06:01 | -2.75 |
| SEVAN Light NaI charged | charged-enriched | 06:09 | -1.08 |
| SEVAN Light 20-cm charged | charged-enriched | 07:07 | -1.46 |
| SEVAN Light 20-cm neutral | neutral-enriched | 04:39 | -1.80 |

## 5. Discussion and conclusions

The 6–7 September 2025 event evolved from a geomagnetic disturbance with weak or ambiguous cosmic-ray modulation into a coherent, network-wide multicomponent depression. Neutron monitors and neutron-sensitive, muon-sensitive, charged, and neutral selections of the SEVAN Aragats detector systems and the international SEVAN network independently observed the stronger 7 September decrease. One strength of the event identification is that a single SEVAN detector system can follow neutron- and penetrating-muon-sensitive channels simultaneously. The particle minima clustered near 06 UT, preceding the local $B_X$ minimum near 08:16 UT and the positive NSEF maximum near 09:00 UT. Solar-wind observations place the first stage in the developing high-speed-stream/CME shock–sheath environment and the intensified second stage within a low-density, enhanced, rotating magnetic-field interval.

A Forbush decrease can reduce cosmic-ray ionization and conductivity at middle latitudes, but the sign and amplitude measured at one location are not determined by that effect alone. Chilingarian (2025) found that candidate Aragats responses attributable to geomagnetic storms were modest, long-lasting, and observable only under verified fair-weather conditions; local clouds, fog, and rapidly changing meteorology generated much larger disturbances. Temperature inversion is therefore treated here only as a possible boundary-layer confounder, not as evidence for a discharge mechanism.

The May 2024 low-latitude observations of Sun et al. (2026) provide an instructive comparison. Their collocated electric-field, pressure, geomagnetic, and ionospheric measurements revealed long-period electric-field disturbances near storm onset and short-period fluctuations shared with pressure and TEC later in the main phase. They associated the former with possible electrodynamic coupling and the latter with atmospheric acoustic variability, while explicitly leaving the causal mechanism unresolved. This reinforces the need to separate timescales and compare independent parameters rather than infer coupling from temporal coincidence alone.

For 6–7 September 2025, the multicomponent particle depression and its precedence over $B_X$ constitute the most robust result. The positive NSEF enhancement following the Forbush decrease has the sign and ordering expected from the mechanism discussed by Chilingarian (2025), but the event occurred under persistent cloud cover and therefore is not a clean fair-weather confirmation. Clouds can modify the local potential gradient by changing space charge, conductivity, and vertical current. The 7 September episode should consequently be classified as a cloudy-condition GMS–FD–NSEF candidate: its temporal ordering is physically suggestive, but attribution requires agreement among the MAKET, GAMMA, and SKL EFM-100 instruments and quantitative control of cloud, humidity, wind, pressure, and boundary-layer variability.